\documentclass{IEEEtran}
\usepackage{amsmath}
\usepackage{nccmath}
\usepackage[utf8]{inputenc} 
\usepackage{epsfig,scalefnt,multirow}
\usepackage{url}
\usepackage{ifthen}
\usepackage{mathtools}
\usepackage{cite}
\usepackage{graphicx}
\usepackage{amssymb}
\usepackage{tabularx}
\usepackage{amsmath}
\usepackage{epstopdf}
\usepackage{epsf}
\usepackage{algorithm}
\usepackage{algpseudocode}
\usepackage{algpascal}
\usepackage{cases}
\usepackage{caption}
\usepackage[labelformat=simple]{subcaption}

\usepackage{stfloats}
\usepackage{float}
\usepackage{xcolor}
\usepackage{tabularx}

\usepackage{epsfig,amsmath,amssymb,epsf,amsthm,scalefnt,multirow}
\usepackage{xcolor}
\usepackage{float}
\usepackage{cite}
\usepackage{psfrag}
\usepackage{gensymb}
\usepackage{cleveref}
\usepackage{mathrsfs}
\usepackage{mathtools}
\usepackage{algpseudocode}
\usepackage{algorithm}
\usepackage{enumerate}

  \def\cC{{\mathcal{C}}} 
 \def\cF{{\mathcal{F}}}  
  \def\cK{{\mathcal{K}}} 
\def\cM{{\mathcal{M}}} \def\cN{{\mathcal{N}}} \def\cO{{\mathcal{O}}} 
\def\cQ{{\mathcal{Q}}}   
 \def\cV{{\mathcal{V}}}

\def\argmin{\mathop{\mathrm{argmin}}}
\def\argmax{\mathop{\mathrm{argmax}}}

\def\Re{\mathop{\mathrm{Re}}}

\def\bSigma{{\pmb{\Sigma}}}

\def\b0{{\pmb{0}}} 

\def\ba{{\mathbf{a}}}  \def\bc{{\mathbf{c}}} 
 \def\bff{{\mathbf{f}}} \def\bg{{\mathbf{g}}} \def\bh{{\mathbf{h}}}
   
\def\bm{{\mathbf{m}}}   \def\bp{{\mathbf{p}}}
\def\bq{{\mathbf{q}}} \def\br{{\mathbf{r}}}  
   \def\bx{{\mathbf{x}}}

\def\bA{{\mathbf{A}}}   
 \def\bF{{\mathbf{F}}}  
\def\bI{{\mathbf{I}}}

\def\bU{{\mathbf{U}}}

\newtheorem*{lemma*}{Lemma}

\begin{document}
	%

	\title{Pinching-Antenna Integrated Cellular Systems (PICS): A Rate-Splitting Approach}

	%
	
	\author{Hyesang Cho, \textit{Member, IEEE}, Dong-Hyun Jung, \textit{Member, IEEE}, and Suhwan Jang, \textit{Member, IEEE}  
		\thanks{			
		H. Cho is with the Department of Electrical and Electronic Engineering, Inha University, Incheon 22212, South Korea (e-mail: hyesang@inha.ac.kr).
		
		D.-H. Jung is with the School of Electronic Engineering, Soongsil University, Seoul, 06978, South Korea (e-mail: dhjung@ssu.ac.kr).
		
		S. Jang is with the Department of Electrical and Computer Engineering, Ajou University, Suwon 16499, South Korea (e-mail: swanjang@ajou.ac.kr).
		
		}
	}

	\maketitle
	

	\begin{abstract} \label{sec:abs} 
	 In this paper, we propose pinching-antenna integrated cellular systems (PICS), a system that jointly utilizes both pinching antennas (PAs) and conventional antennas (CAs) to reap the benefits of both antenna structures.
	 To fully exploit the potential of PICS, rate-splitting multiple access (RSMA) is adopted, where the PAs transmit only the common stream, while the CAs transmit both common and private streams.
	 A minimum rate maximization problem is then formulated to jointly optimize the CA beamformers, PA locations, power allocation, and rate-split.
	 To solve the non-convex problem, we use an alternating optimization approach, where the beamformers, power allocation, and rate-split are optimized using the successive convex approximation (SCA) approach with a penalty term.
	 The PA locations are then sequentially optimized by minimizing the penalty term.
	 Furthermore, to compensate for the high complexity of the optimization-based algorithm, we develop a low complexity algorithm that strictly distinguishes the roles of the PAs and CAs so that the CAs transmit only the private streams.
	 For the low complexity algorithm, the PA locations are determined via two steps based on the large-scale fading power and phase refinement, and the zero-forcing beamformers are adopted for the CA beamformers.
	 The remaining problem only requires the optimization of power and rate-split, greatly reducing the number of variables.
	 Simulation results demonstrate that the proposed algorithms achieve superior performance compared to existing benchmarks, verifying the synergistic benefits of the proposed PICS framework.
	\end{abstract}
	
	
	


	
	\section{Introduction}\label{sec:intro}	
	
	Wireless communication systems are continuously evolving to support increasing performance demands \cite{NextGen6G, Demand6G}.
	To meet these demands, multiple-input multiple-output (MIMO) technology was introduced for the current generation, enabling unprecedented performance via high beamforming and spatial multiplexing gains \cite{MIMO,MassiveMIMO}.
	Although these gains meet current requirements, innovative steps are required for next-generation communications.
	To advance conventional antenna (CA) systems that have the limitation of fixed antenna locations, recent wireless technologies explore flexible communication systems such as movable antenna (MA), fluid antenna system (FAS), and reconfigurable intelligent surface (RIS) \cite{MA, FASFund, FAS, RIS}.
	By controlling the antenna positions or reconfiguring the wireless channel, these technologies can provide additional degrees of freedom (DoFs) to enhance communication performance.
	While these technologies can control the wireless channel by modifying the phase of the channel, they cannot control the large-scale pathloss.
	
	Recently, a novel flexible antenna technology termed pinching-antenna systems (PASS) has emerged as a promising solution to overcome the limitations of CA systems \cite{PASSOverview, PASSTutorial,PASSSurvey}. 
	In PASS, pinching antennas (PAs) are activated at flexible locations along a dielectric waveguide, where the guided signals are radiated into free space through the activated PAs. 
	By controlling the PA locations, the radiation points can be adjusted to the vicinity of the serving users, significantly reducing the large-scale pathloss compared to fixed antenna systems.
	Moreover, PASS can flexibly create favorable line-of-sight (LoS) links and control the phases of the received signals via the PA locations.
	With its promising capabilities, PASS has attracted considerable attention to explore its potential in wireless communication systems \cite{P0, P1, P2, P3}.
	The demonstration by NTT DoCoMo in \cite{P0} introduced the concept of PAs using dielectric waveguides and showed its potential for flexible antenna deployment.
	An element-wise sequential optimization framework to jointly design the baseband and pinching beamformers for sum-rate maximization in multi-user (MU) PASS was proposed in \cite{P1}.
	In \cite{P2}, a physics-based PASS model was developed, and the transmit and pinching beamformers were jointly optimized to minimize the transmit power.
	The capacity region of MU PASS was characterized in \cite{P3} for both uplink and downlink communications, considering single- and multiple-pinch scenarios.
	
	Owing to these attractive characteristics, the integration of PASS with other technologies is also being actively explored \cite{PINT1, PINT2, PINT3, PINT4}.
	The incorporation of PASS with integrated sensing and communication (ISAC) by utilizing separate waveguides for communication and sensing was done in \cite{PINT1}.
	The work in \cite{PINT2} combined PASS with simultaneously transmitting and reflecting RISs (STAR-RISs), where PA locations, STAR-RIS coefficients, and resource allocation were jointly optimized.
	A PASS-assisted simultaneous wireless information and power transfer (SWIPT) system was investigated in \cite{PINT3}, where PA locations and power allocation were optimized to support information and energy receivers.
	The work in \cite{PINT4} incorporated physical layer security (PLS) into PASS by optimizing PA activation and beamforming to enhance secrecy performance.

	However, most studies have considered PASS-only architectures, where the users are served solely through one or multiple waveguides.
	While a PASS-only architecture can still significantly enhance communication performance, resources that already exist are being neglected for most PASS scenarios, i.e., the CA technology already widely used and deployed for cellular communication. 
	Specifically, CAs can provide spatial multiplexing gains through multi-antenna beamforming, whereas PAs can reduce the propagation loss by adjusting the radiation locations. 
	Therefore, using a PASS-only architecture overlooks the potential benefits of jointly exploiting these complementary characteristics.
	
	To fully reap the benefits of both PAs and CAs, we consider pinching-antenna integrated cellular systems (PICS), where a single base station (BS) uses both PAs and CAs to simultaneously transmit signals to the users.
	By utilizing the CA arrays together with the flexible PA locations, PICS can exploit both spatial beamforming and position-domain channel reconfiguration to enhance communication performance.
	A pioneering study on this concept was conducted in \cite{PIC1}, where the joint transmission of PAs and CAs was investigated. 
	However, the work was limited to a single-user scenario, where the inter-user interference (IUI) or MU beamforming concepts were not considered.
	
	One major challenge in extending PICS to an MU scenario is the limited spatial multiplexing capability of PASS. 
	Specifically, multiple PAs activated along a single waveguide radiate the same guided signal, and hence cannot independently transmit spatially precoded data streams as in conventional multi-antenna systems.
	Therefore, directly extending conventional space division multiple access (SDMA) to PICS may cause severe IUI. 
	To mitigate this problem, we consider rate-splitting multiple access (RSMA), which is a general framework subsuming SDMA and non-orthogonal multiple access (NOMA), known to achieve superior performance \cite{RSMA,RSMABridge}.
	RSMA splits the messages intended for the users into common and private parts, where the common parts are encoded into a common stream decoded by multiple users, and the private parts are encoded and transmitted to their intended users. 
	Through successive interference cancellation (SIC), each user first decodes and subtracts the common stream before decoding its private stream. 
	By flexibly controlling the power ratio of the common and private streams, RSMA finds the balance of interference and noise that the users experience \cite{RSMASurvey}.
	
	Motivated by the benefits of RSMA, several recent studies have investigated the integration of RSMA and PASS \cite{PASSRSMA1, PASSRSMA2, PASSRSMA3}. 
	The work in \cite{PASSRSMA1} considered a multi-waveguide PASS system utilizing RSMA, where PA activation and waveguide beamforming were optimized to maximize the sum rate.
	In \cite{PASSRSMA2}, PASS was integrated with movable signals and RSMA to improve max-min fairness.
	A multi-waveguide and multi-carrier PASS system was investigated in \cite{PASSRSMA3}, where RSMA was utilized to enhance robustness to imperfect PA positioning.
	By exploiting the flexible PA locations and the interference management capability of RSMA, these approaches have demonstrated the potential to enhance communication performance in PASS. 
	However, these studies have focused on PASS-only architectures without jointly utilizing CA arrays.
	
	By considering the unique characteristics of the joint use of PAs and CAs, we consider an RSMA framework tailored to PICS, where the PAs and CAs serve different roles in transmitting the common and private streams. 
	Specifically, the CAs maintain their original role and transmit both common and private streams through spatial beamforming, whereas the PAs are dedicated to transmitting only the common stream. 
	Through this architecture, the CAs can spatially multiplex the private streams while the common stream is jointly transmitted by the PAs and CAs. 
	This is because the PAs do not have the capability to spatially separate multiple data streams, but can distribute their signals towards all users simultaneously.
	Hence, the PAs are not adequate for multi-stream signals, but are beneficial to the common stream that must be decoded by all users.
	
	In this paper, we consider an MU multiple-input single-output (MISO) downlink communication system where a single BS simultaneously uses CAs to transmit the signals via free space and PAs to transmit signals along a dielectric waveguide.
	We then aim to maximize the minimum rate among the users.
	The contributions are as follows.

	\begin{itemize}
		\item We propose PICS, a communication system that jointly utilizes PAs and CAs to fully reap the potential of both antenna structures.
		To exploit the benefits and remedy the limitations of this system, we consider RSMA, where the CAs transmit both the common stream and private streams via spatial multiplexing, and the PAs transmit the common stream.
		This allows a complementary relationship.
		The PAs do not have the capability to spatially separate multiple beams, which can be alleviated with the CAs.
		For the CAs, as the common stream must be decoded by all users, the common rate is restrained by the weakest user.
		This can be easily compensated with the use of PAs, as they can actively position the antennas to benefit the user restricting the common rate.

		\item  	We formulate a minimum rate maximization problem considering PICS, where the BS distributes the resources to the PAs and CAs.
		We optimize the CA beamformers, PA locations, power allocation, and the rate-split.
		The optimization problem is meticulously reformulated and solved via alternating optimization, where we first optimize the beamformers, power allocation, and rate-split by introducing slack variables and penalty terms, solved through the successive convex approximation (SCA) approach.
		The PA locations are then selected with a carefully defined slack variable, requiring simple sequential one-dimensional searches to determine the final locations.
		
		\item 	To compensate for the high complexity of the proposed optimization algorithm, we develop a low complexity algorithm.
		For the low complexity algorithm, through the insight obtained by the results from the optimization algorithm, we first reduce the complexity of the system by eliminating the common stream at the CAs.
		Next, by exploiting the fact that the large-scale factor and phase vary at different rates, we develop a two-step process to determine the PA locations.
		For the first step, the PA locations are placed based on large-scale parameters, where we aim to maximize the harmonic mean of the large-scale fading factors, encouraging better common rates.
		Next, the PA locations are refined to enforce coherent combination of the signals.
		After the PA locations are determined, the zero-forcing (ZF) beamformers are adopted for the CA beamformers.
		Finally, the power and rate-split are optimized, which results in an incredible reduction of optimization variables.
		
		\item Simulation results corroborate the potential of our proposed PICS framework, where our optimization approach greatly outperforms CA-only and PA-only scenarios.
		Moreover, our low complexity algorithm has only a marginal performance loss compared to the optimization approach, and consistently achieves higher performance than existing benchmarks that utilize optimization.
		This verifies that our well-designed low complexity algorithm exploits the benefits of PICS even with low complexity.
		Finally, the results show that even by sharing only the power resources between the PAs and CAs, sufficient performance can be attained.

	\end{itemize}

	The rest of the paper is organized as follows.
	The proposed PICS framework is described in Section \ref{sec:model}.
	The optimization approach is delineated in Section \ref{sec: optalg}.
	Section \ref{sec:low} describes the low complexity algorithm.
	Section \ref{sec: simul} corroborates the performance of our proposed algorithms.
	Finally, Section \ref{sec:concl} concludes the paper.

	\textbf{Notation:} Lowercase and uppercase boldface letters represent column vectors and matrices. $\bA^{*}$  and $\bA^{\mathrm{H}}$ denote the conjugate and conjugate transpose of the matrix $\bA$. 
	$\lVert \bA \rVert_{\mathrm{F}}$ denotes the Frobenius norm of the matrix $\bA$.
	${\mathbb{C}}^{m \times n}$ and ${\mathbb{R}}^{m \times n}$ represent the sets of all $m \times n$ complex and real matrices. 
	$|{\cdot}|$ denotes the absolute value of the scalar, and $\lVert \cdot \rVert $ represents the $\ell_2$-norm of the vector. 
	$\mathcal{O}$ denotes the Big-O notation. 
	$\cC \cN(\bm,\bSigma)$ denotes the circularly symmetric complex Gaussian distribution with mean $\bm$ and covariance $\bSigma$.
	
	\begin{figure}[t] 
		\centering
		\includegraphics[width=0.9 \columnwidth]{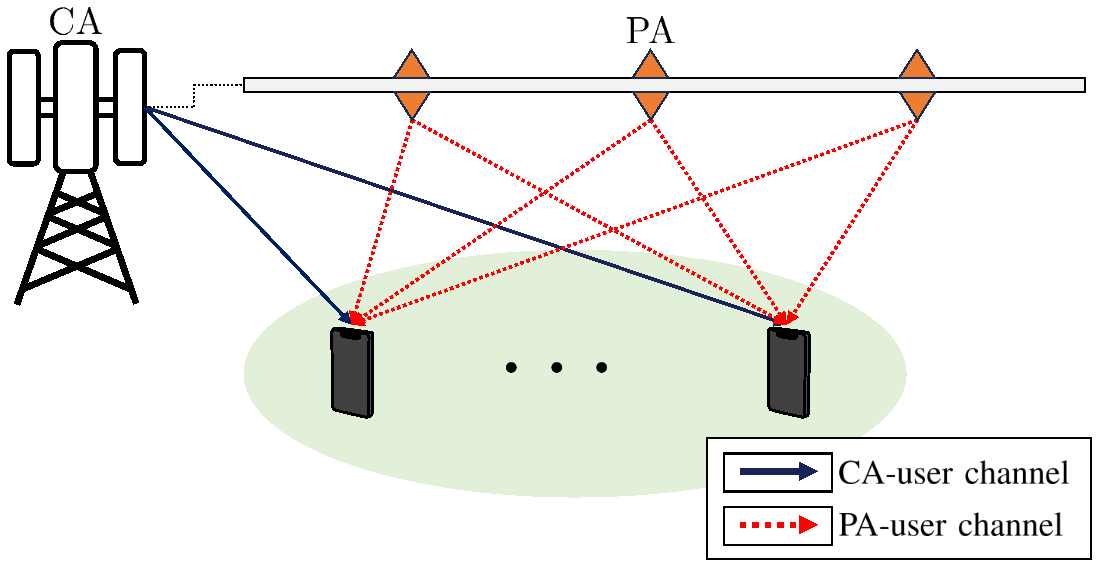}
		\caption{MU-MISO downlink system with both PAs and CAs.} 
		\label{fig:System}
	\end{figure}

	\section{System Model}\label{sec:model}
	
	In this paper, we consider an MU-MISO downlink PICS system serving $K$ single-antenna users.
	The BS consists of $N$ transmit antennas, denoted as CAs, and a single dielectric waveguide that has $M$ PAs, where we assume that the BS can fully control and distribute the resources within the PAs and CAs.
	The locations of the center of the CAs and the $k$-th user are defined as $\bar{\br}_{\mathrm{C}} = [0, 0, z_{\mathrm{C}}]^{\mathrm{T}}$ and $\bar{\br}_k = [x_k, y_k, z_k]^{\mathrm{T}}$.
	Assuming that the waveguide is deployed along the x-axis, the location of the $m$-th PA is defined as $\bar{\br}_m = [q_m, y_0, z_0 ]^{\mathrm{T}}$.
	Note that as the PA location moves along the x-axis, only $q_m$ is a variable dependent on the PA index.
	Furthermore, we collect the x-axis locations of the PAs as a single vector as $\bq = [ q_1, \cdots, q_M ]^{\mathrm{T}}$.

	\subsection{Channel Model}
	The channel between the CAs and the $k$-th user is defined as
	\begin{align}
		\bh_k = \sqrt{\frac{\eta}{r_{\mathrm{C},k}^{\alpha_{\mathrm{C}}}}} \left( \sqrt{\frac{\kappa}{\kappa+1}} \ba \left( \psi_k, \phi_k \right) + \sqrt{\frac{1}{\kappa + 1}}\tilde{\bh}_k \right),
	\end{align}
	where we assume a Rician distribution with $\kappa$ as the Rician $\kappa$-factor, and $\tilde{\bh}_k \sim \cC \cN \left( \b0, \bI_N \right)$. 
	The variable $\eta$ is the pathloss at a reference distance of $1$ m, $r_{\mathrm{C},k}$ is the distance between the CAs and the $k$-th user defined as $r_{\mathrm{C},k} = \lVert \bar{\br}_{\mathrm{C}} - \bar{\br}_{k} \rVert$, and $\alpha_{\mathrm{C}}$ is the pathloss exponent for the CA-user channels. The variables $\psi_k$ and $\phi_k$ are the azimuth and elevation angles-of-departure (AoDs) from the CAs to the $k$-th user.	
	Assuming a uniform planar array (UPA) structure on the yz-plane, the array response vector of the $k$-th user is defined as
	\begin{align}
		\ba \left( \psi_k, \phi_k \right) &= \left[ 1, \cdots, \exp \left( j \pi (N_{\mathrm{y}} - 1) \theta_{\mathrm{y},k}   \right)  \right]^{\mathrm{T}} \notag \\
		&\otimes \left[ 1, \cdots, \exp \left( j \pi  (N_{\mathrm{z}} - 1) \theta_{\mathrm{z},k}   \right)  \right]^{\mathrm{T}},
	\end{align}
	where the antenna spacing is assumed to be half-wavelength, and the variables $\theta_{\mathrm{y},k}$ and $\theta_{\mathrm{z},k}$ are defined as $\theta_{\mathrm{y},k} = \cos \phi_k \sin \psi_k$ and $\theta_{\mathrm{z},k} = \sin \phi_k$.
	The numbers of antennas along the y- and z-axes are defined as $N_{\mathrm{y}}$ and $N_{\mathrm{z}}$ satisfying $N = N_{\mathrm{y}} N_{\mathrm{z}}$.
	
	The free-space channel between the PAs and the $k$-th user is defined as $\bg_k  \in \mathrm{C}^{M \times 1}$, where the $m$-th component is expressed as
	\begin{align}
		g_{k,m} = \sqrt{\frac{\eta}{r_{k,m}^{\alpha_{\mathrm{P}}}}} e^{- j \frac{2 \pi}{\lambda} r_{k,m}}, \label{eq:loc1}
	\end{align}
	with $\alpha_{\mathrm{P}}$ the pathloss exponent of the PA-user channel, and $\lambda$ the wavelength.
	The variable $r_{k,m}$ is the distance between the $m$-th PA and $k$-th user, given as
	\begin{align}
		r_{k,m} = \lVert \bar{\br}_{k} - \bar{\br}_m \rVert = \sqrt{ \left(x_k - q_m\right)^2 + \mu_k},
	\end{align}
	where $\mu_k = (y_k - y_0)^2 + (z_k - z_0)^2$.
	We observe that by judiciously controlling the locations of the PAs, the free-space pathloss can be decreased.
	We assume an LoS-dominant channel for the PA-user channel, i.e., $\alpha_{\mathrm{P}} = 2$ \cite{PASSRate, P2}.
	
	Assuming a lossless waveguide\footnote{This is plausible as the attenuation through a dielectric waveguide is less than $0.01$ dB/m \cite{PASSTutorial}.}, the in-waveguide channel of the $m$-th PA from the BS is defined as \cite{PASSRate}
	\begin{align}
		f_{\mathrm{P},m} = p_m e^{j \frac{2 \pi n_g}{\lambda} q_m }, \label{eq:loc2}
	\end{align}
	where $p_m^2$ is the signal power radiated through the $m$-th PA, and $n_g$ is the effective refractive index of the waveguide.
	The overall power consumed via the waveguide is denoted as $P_{\mathrm{P}} = \sum_{m \in \cM} p_m^2$, where $\cM = \left\{ 1, \cdots, M\right\}$.
	The overall in-waveguide channel is defined as $\bff_{\mathrm{P}} = [f_{\mathrm{P}, 1} , \cdots, f_{\mathrm{P},M}]^{\mathrm{T}}$, where we can control $\bff_{\mathrm{P}} $ via controlling the PA locations.
	
	\begin{figure}[t] 
		\centering
		\includegraphics[width=0.9 \columnwidth]{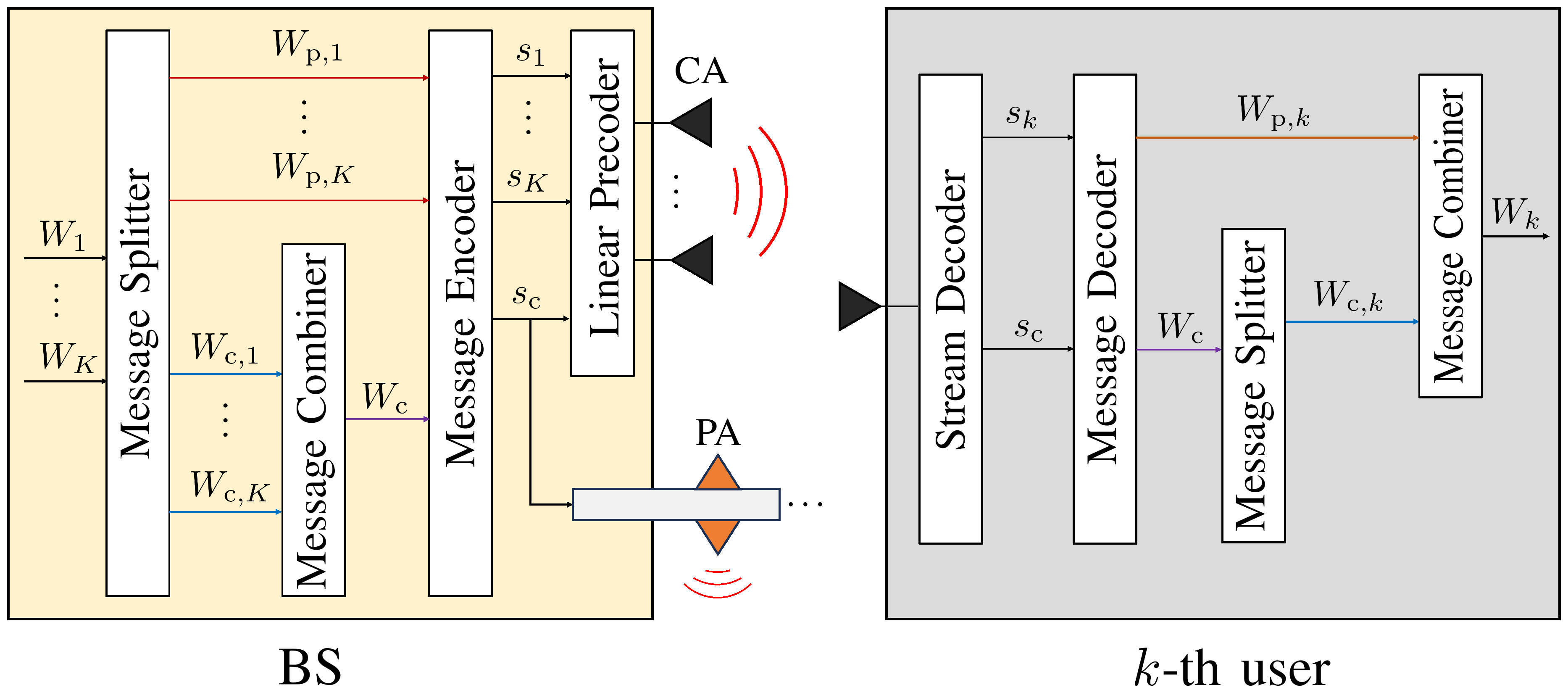}
		\caption{1-layer RSMA framework for PICS.} 
		\label{fig:System_1layer}
	\end{figure}
	
	\subsection{Signal Model}
	
	To reap the benefits of PICS, we adopt the 1-layer RSMA framework as depicted in Fig. \ref{fig:System_1layer}, which utilizes $K$ private streams and a single common stream dedicated for all users.
	In 1-layer RSMA, the data $W_k$ dedicated for the $k$-th user is split into a common part $W_{\mathrm{c},k}$ and a private part $W_{\mathrm{p},k}$.
	The common parts are concatenated into a single common message $W_{\mathrm{c}} = \left\{W_{\mathrm{c},k}\right\}_{k \in \cK}$, with $\cK = \left\{ 1, \cdots, K\right\}$.
	The common message is then encoded into a common stream $s_{\mathrm{c}}$ dedicated for all the users.
	The private part $W_{\mathrm{p},k}$ is encoded into a private stream $s_k$, dedicated to the $k$-th user.	
	The transmit signal at the CAs is given as
	\begin{align}
		\bx_{\mathrm{C}} = \sum_{k \in \cK} \bff_k s_k +  \bff_{\mathrm{c}} s_{\mathrm{c}},
	\end{align}
	where $\bff_{\mathrm{c}}  \in \mathbb{C}^{N \times 1}$ and $\bff_k \in \mathbb{C}^{N \times 1}$ are the common stream beamformer and private stream beamformer towards the $k$-th user, respectively.
	The transmit power consumption from the CAs is defined as $P_{\mathrm{C}} =\sum_{k \in \cK}  \lVert \bff_k \rVert^2 + \lVert \bff_{\mathrm{c}} \rVert^2$.
	Finally, the transmit signal through the waveguide is expressed as
	\begin{align}
		\bx_{\mathrm{P}} = \bff_{\mathrm{P}} s_{\mathrm{c}},
	\end{align}
	where only the common stream is transmitted.
	
	The received signal at the $k$-th user is expressed as
	\begin{align}
		y_k &= \bh_k^{\mathrm{H}} \bx_{\mathrm{C}} + \bg_k^{\mathrm{H}} \bx_{\mathrm{P}} + n_k \notag \\
			&= \left(\bh_k^{\mathrm{H}} \bff_{\mathrm{c}} + \bg_k^{\mathrm{H}} \bff_{\mathrm{P}}  \right) s_{\mathrm{c}} + \sum_{j \in \cK} \bh_k^{\mathrm{H}} \bff_j s_j + n_k,
	\end{align}
	where $n_k \sim \cC \cN (0, \sigma^2)$ is the additive white Gaussian noise (AWGN) with noise power $\sigma^2$.
	We observe that the received signal is composed of the signals transmitted from both the PAs and CAs.
	Following the convention of RSMA, each user first decodes the common stream \cite{RSMA}, where the common rate of the $k$-th user is expressed as
	\begin{align}
		R_{\mathrm{c},k} = \log_2 \left(  1 + \frac{\lvert \bh^{\mathrm{H}}_k \bff_c + \bg^{\mathrm{H}}_k \bff_{\mathrm{P}} \rvert^2}{\sum_{j \in \cK} \lvert\bh_k^\mathrm{H} \bff_j \rvert^2+ \sigma^2}     \right).
	\end{align}
	Since the PAs transmit the common stream, the signal term contains the PA signal.
	As the common stream must be decoded by all the users, the common rate is constrained as
	\begin{align}
		R_{\mathrm{c}} \leq R_{\mathrm{c},k} , \forall k \in \cK,
	\end{align}
	and the common achievable rate consists of the common parts of the users as
	\begin{align}
		\sum_{k \in \cK} C_k  \leq R_{\mathrm{c}},
	\end{align}
	where $C_k$ is the data portion of the $k$-th user within the common stream.
	
	After decoding the common stream, the users conduct successive interference cancellation (SIC) to subtract the interference from the common stream.
	The achievable rate of the $k$-th private stream can then be expressed as
	\begin{align}
		R_{\mathrm{p},k} = \log_2 \left(  1 + \frac{\lvert \bh^{\mathrm{H}}_k \bff_k  \rvert^2}{\sum_{j \ne k} \lvert\bh_k^\mathrm{H} \bff_j \rvert^2+ \sigma^2}     \right),
	\end{align}
	where we observe that the interference from the common stream has been eliminated.
	The overall data rate towards the $k$-th user can be finally defined as $R_k = R_{\mathrm{p},k} + C_k$.
	
	\subsection{Problem Formulation}
	
	In this subsection, we formulate the overall optimization problem.
	To maintain fairness among users via RSMA, we aim to maximize the minimum rate.
	The overall problem is formulated as
	\begin{align}
		\mathrm{(P1):} \max_{\bF, \bc, \bq, \bp} \ &\min_{k \in \cK} R_k \notag \\
		\mathrm{s.t.} \ &\sum_{j \in \cK} C_j \leq R_{\mathrm{c},k}, \tag{1-a} \label{eq:1-a} \\
		&C_k \geq 0, \tag{1-b} \label{eq:1-b}\\
		&\lVert \bff_\mathrm{c} \rVert^2 + \sum_{k \in \cK} \lVert \bff_k \rVert^2 \leq P_{\mathrm{C}}, \tag{1-c} \label{eq:1-c}\\
		&\sum_{m \in \cM} p_m^2 \leq P_{\mathrm{P}}, \tag{1-d} \label{eq:1-d}\\
		&P_{\mathrm{C}} + P_{\mathrm{P}} \leq P, \tag{1-e} \label{eq:1-e}\\
		& 0 \leq q_1, \tag{1-f} \label{eq:1-f}\\
		&q_{m} - q_{m-1} \geq \Delta, \tag{1-g} \label{eq:1-g}\\
		&q_M \leq L, \tag{1-h} \label{eq:1-h}
	\end{align}
	where $\bF = \left[ \bff_1, \cdots, \bff_K, \bff_{\mathrm{c}}\right]$, and $\bc = \left[C_1, \cdots , C_K \right]^{\mathrm{T}}$.
	The terms $\forall k, m$ are omitted for ease of exposition.
	The constraints \eqref{eq:1-a} and \eqref{eq:1-b} express the common stream constraint.
	The constraints \eqref{eq:1-c}, \eqref{eq:1-d}, and \eqref{eq:1-e} express the power constraint of the CA, PA, and total power, respectively, where $P$ is the available total power.
	The constraints \eqref{eq:1-f}, \eqref{eq:1-g}, and \eqref{eq:1-h} express the initial PA location, inter-PA distance, and final PA location constraints, where $\Delta$ is the minimum PA distance, and $L$ is the length of the waveguide.

	\section{Proposed Algorithm} \label{sec: optalg}
	In this section, we delineate our proposed optimization algorithm, where the overall process is summarized into the following steps.
	First, we deploy several slack variables to reformulate (P1) into a tractable form.
	Second, we alternatingly optimize the beamformer with the slack variables and the PA locations until convergence.
	The beamformer and slack variables are optimized via the successive convex approximation (SCA) approach, and the PA locations are optimized via sequential one-dimensional searches.
	
	To solve the non-convex optimization problem (P1), we must first alleviate the intractability induced from the PA location variable $\bq$, which has an involved form within exponential functions as in \eqref{eq:loc1} and \eqref{eq:loc2}.
	To achieve this goal, we first introduce a slack variable $\bU \in \mathbb{C}^{K \times M}$, where the $(k,m)$-th component of $\bU$ satisfies the relationship
	\begin{align}
		u_{k,m} = g_{k,m}^* f_{\mathrm{P},m}.
	\end{align}
	With the new slack variable, the problem can be reformulated as
	\begin{align}
		\mathrm{(P1.1):} \max_{\bF, \bc, \bq, \bp, \bU, t} \ & t \notag \\
		\mathrm{s.t.} \ &\text{\eqref{eq:1-b}-\eqref{eq:1-h}}, \notag \\
		&C_k + R_{\mathrm{p,k}} \geq t, \tag{1.1-a} \label{eq:1.1-a} \\
		&\sum_{j \in \cK} C_j \leq \tilde{R}_{\mathrm{c},k}, \tag{1.1-b} \label{eq:1.1-b} \\
		&u_{k,m} = g_{k,m}^* f_{\mathrm{P},m}, \tag{1.1-c} \label{eq:1.1-c}
	\end{align}
	where $t$ is an additional slack variable to alleviate the minimum operation in the objective with the constraint \eqref{eq:1.1-a}, and $\tilde{R}_{\mathrm{c},k}$ is defined as
	\begin{align}
		\tilde{R}_{\mathrm{c},k} = \log_2 \left(  1 + \frac{\lvert \bh^{\mathrm{H}}_k \bff_c + \sum_{m \in \cM} u_{k,m} \rvert^2}{\sum_{j \in \cK} \lvert\bh_k^\mathrm{H} \bff_j \rvert^2+ \sigma^2} \right).
	\end{align}
	Note that even with the slack variables, the reformulated problem (P1.1) is equivalent to (P1) and preserves optimality.
	For the next step, we solve (P1.1) via alternating optimization.
	
	\subsection{Beamformer and Slack Variable Optimization}
	We first optimize the beamformer and slack variables while assuming that the PA locations are fixed.
	However, with $\bq$ fixed, we observe that the slack variable $\bU$ is strictly confined due to the constraint \eqref{eq:1.1-c}.
	To relieve this issue, we include a penalty term in the objective function as
	\begin{align}
		\mathrm{(P2):} \max_{\bF, \bc, \bp, \bU, t} \ & t - \rho \sum_{k \in \cK} \sum_{m \in \cM} \lvert u_{k,m} - g_{k,m}^* f_{\mathrm{P},m} \rvert^2 \notag \\
		\mathrm{s.t.} \ &\text{\eqref{eq:1-b}-\eqref{eq:1-e}, \eqref{eq:1.1-a}, \eqref{eq:1.1-b}}, \notag
	\end{align}
	and relax the constraint \eqref{eq:1.1-c}, where $\rho$ is a penalty factor.
	When $\rho$ is small, the optimization problem will mainly focus on maximizing the minimum rate.
	In contrast, when $\rho$ is large, the optimization problem will focus on minimizing the penalty term, enforcing the constraint \eqref{eq:1.1-c}. 
	Note that (P2) does not contain the constraints regarding $\bq$, as we assume that the PA locations are fixed.
	As (P2) is still intractable due to the non-convex data rate expressions in constraints \eqref{eq:1.1-a} and \eqref{eq:1.1-b}, we further transform the problem as
	\begin{align}
		\mathrm{(P2.1):} \max_{\cV_{\mathrm{(P2.1)}}} \ & t - \rho \sum_{k \in \cK} \sum_{m \in \cM} \lvert u_{k,m} - g_{k,m}^* f_{\mathrm{P},m} \rvert^2 \notag \\
		\mathrm{s.t.} \ &\text{\eqref{eq:1-b}-\eqref{eq:1-e}}, \notag \\
		&\zeta_{\mathrm{c},k} \geq \sum_{j \in \cK} \lvert \bh_k^{\mathrm{H}} \bff_j \rvert^2 + \sigma^2, \tag{2.1-a} \label{eq:2.1-a} \notag \\
		&\zeta_{\mathrm{p},k} \geq \sum_{j \ne k} \lvert \bh_k^{\mathrm{H}} \bff_j \rvert^2 + \sigma^2, \tag{2.1-b} \label{eq:2.1-b} \notag \\
		&\frac{\lvert \bh_k^{\mathrm{H}} \bff_{\mathrm{c}} + \sum_{m \in \cM} u_{k,m} \rvert^2}{\zeta_{\mathrm{c},k}} \geq \frac{1}{\xi_{\mathrm{c},k}}, \tag{2.1-c} \label{eq:2.1-c} \notag \\ 
		&\frac{\lvert \bh_k^{\mathrm{H}} \bff_{k} \rvert^2}{\zeta_{\mathrm{p},k}} \geq \frac{1}{\xi_{\mathrm{p},k}}, \tag{2.1-d} \label{eq:2.1-d} \notag \\
		&\log_2 \left( 1 + \frac{1}{\xi_{\mathrm{c},k}} \right) \geq \sum_{j \in \cK} C_j, \tag{2.1-e} \label{eq:2.1-e} \notag \\
		&C_k +  \log_2 \left( 1 + \frac{1}{\xi_{\mathrm{p},k}} \right) \geq t,  \tag{2.1-f} \label{eq:2.1-f} \notag 
	\end{align}
	where $\cV_{\mathrm{(P2.1)}} = \left\{\bF, \bc, \bp, \bU, t, \boldsymbol{\zeta}_{\mathrm{c}}, \boldsymbol{\zeta}_{\mathrm{p}}, \boldsymbol{\xi}_{\mathrm{c}}, \boldsymbol{\xi}_{\mathrm{p}}\right\}$ is the variable set, and the new slack variables are defined as $\boldsymbol{\zeta}_{\mathrm{c}} = \left[ \zeta_{\mathrm{c},1} , \cdots, \zeta_{\mathrm{c},K} \right]^{\mathrm{T}}, \boldsymbol{\zeta}_{\mathrm{p}} = \left[ \zeta_{\mathrm{p},1} , \cdots, \zeta_{\mathrm{p},K} \right]^{\mathrm{T}}, \boldsymbol{\xi}_{\mathrm{c}} = \left[ \xi_{\mathrm{c},1} , \cdots, \xi_{\mathrm{c},K} \right]^{\mathrm{T}},$ and $\boldsymbol{\xi}_{\mathrm{p}} = \left[ \xi_{\mathrm{p},1} , \cdots, \xi_{\mathrm{p},K} \right]^{\mathrm{T}}$. 
	While the reformulated problem is equivalent to (P2), it still has non-convex constraints \eqref{eq:2.1-c}-\eqref{eq:2.1-f}.
	However, as the left-hand sides (LHSs) of the constraints \eqref{eq:2.1-c}-\eqref{eq:2.1-f} are all convex functions, we are motivated to use the successive convex approximation (SCA) approach \cite{SCA}.
	
	By transforming the problem with surrogate functions, the final surrogate problem is formulated as
	\begin{align}
		\mathrm{(P2.2):} \max_{\cV_{\mathrm{(P2.1)}}} \ & t - \rho \sum_{k \in \cK} \sum_{m \in \cM} \lvert u_{k,m} - g_{k,m}^* f_{\mathrm{P},m} \rvert^2 \notag \\
		\mathrm{s.t.} \ &\text{\eqref{eq:1-b}-\eqref{eq:1-e}, \eqref{eq:2.1-a}, \eqref{eq:2.1-b}}, \notag \\
		&\tilde{\gamma}^{(\ell)} \left( z_{\mathrm{c},k}, \zeta_{\mathrm{c},k} \right) \geq \frac{1}{\xi_{\mathrm{c},k}}, \tag{2.2-a} \label{eq:2.2-a} \notag \\ 
		&\tilde{\gamma}^{(\ell)} \left( z_{\mathrm{p},k}, \zeta_{\mathrm{p},k} \right) \geq \frac{1}{\xi_{\mathrm{p},k}}, \tag{2.2-b} \label{eq:2.2-b} \notag \\ 
		&\tilde{R}^{(\ell)} (\xi_{\mathrm{c},k}) \geq \sum_{j \in \cK} C_j, \tag{2.2-c} \label{eq:2.2-c} \notag \\
		&C_k +  \tilde{R}^{(\ell)} (\xi_{\mathrm{p},k}) \geq t,  \tag{2.2-d} \label{eq:2.2-d} \notag 
	\end{align}
	where the surrogate functions are first-order Taylor expansions of the original functions, defined as 
	\begin{align}
		\tilde{ \gamma}^{(\ell)} (z, \zeta) &= \frac{2 \Re \left\{ \left(z^{(\ell)}\right)^* z \right\}}{\zeta^{(\ell)}} - \frac{\lvert z^{(\ell)} \rvert^2}{\left(\zeta^{(\ell)}\right)^2} \zeta, \\
		\tilde{R}^{(\ell)} (\xi) &= \log_2 \left( 1 + \frac{1}{\xi^{(\ell)}} \right) - \frac{\xi - \xi^{(\ell)}}{\ln (2) \xi^{(\ell)} ( 1 + \xi^{(\ell)})},
	\end{align}
	with 
	\begin{align}
		z_{\mathrm{c},k} =  \bh_k^{\mathrm{H}} \bff_{\mathrm{c}} + \sum_{m \in \cM} u_{k,m}, \ z_{\mathrm{p},k} = \bh_k^{\mathrm{H}} \bff_{k},
	\end{align}
	and $z^{(\ell)}, \zeta^{(\ell)},$ and $\xi^{(\ell)}$ are the local points at the $\ell$-th iteration.
	As (P2.2) is in a standard convex optimization form, a global optimal solution can be obtained via convex optimization tools such as CVX. 
	Furthermore, by iteratively solving the problem while updating the local points with the solution of the previous iteration, the SCA approach guarantees a stationary point solution of the original optimization problem (P2) \cite{SCA}.
	
	\subsection{PA Location Optimization}
	For the PA location optimization, we assume that the other variables are fixed.
	Since the position vector $\bq$ is only related to the penalty term in the objective of (P2), the optimization problem reduces to
	\begin{align}
		\mathrm{(P3):} \min_{\bq} \ &  \rho \sum_{k \in \cK} \sum_{m \in \cM} \lvert u_{k,m} - g_{k,m}^* f_{\mathrm{P},m} \rvert^2 \notag \\
		\mathrm{s.t.} \ &\text{\eqref{eq:1-f}-\eqref{eq:1-h}}. \notag
	\end{align}
	For the objective function in (P3), we observe that the position variables can be separated, where the problem for the $m$-th PA location can be expressed as 
	\begin{align}
		\mathrm{(P3.1):} \min_{q_m} \ &  \rho \sum_{k \in \cK} \lvert u_{k,m} - \sqrt{\frac{\eta}{r_{k,m}^{\alpha_{\mathrm{P}}}}}  p_m e^{\frac{j 2 \pi}{\lambda} \left( n_g q_m + r_{k,m}\right) } \rvert^2 \notag \\
		\mathrm{s.t.} \ &\text{\eqref{eq:1-f}-\eqref{eq:1-h}}. \notag
	\end{align}
	Therefore, the positions can be obtained via a one-dimensional search as
	\begin{align}
		q_m^{\star} = \argmin_{q_m \in \cQ_m} \sum_{k \in \cK} \lvert u_{k,m} - \sqrt{\frac{\eta}{r_{k,m}^{\alpha_{\mathrm{P}}}}}  p_m e^{\frac{j 2 \pi}{\lambda} \left( n_g q_m + r_{k,m}\right) } \rvert^2, \label{eq:location}
	\end{align}
	from the first location to the $M$-th location, where $\cQ_m$ represents the feasible PA location set satisfying the constraints \eqref{eq:1-f}-\eqref{eq:1-h}.
	The overall algorithm is summarized in Algorithm 1, where we first start with a small $\rho$ to encourage exploration, and gradually increase $\rho$ so that the constraint \eqref{eq:1.1-c} is met with equality.
	
	\begin{algorithm}[t]
		\begin{algorithmic} [1]
			\caption{Pseudocode for optimization algorithm}
			\State \textbf{Initialization:} Initialize $\bF^{(0)}, \bc^{(0)}, \bq^{(0)}, \bp^{(0)}, \rho = \rho_0$
			\Repeat
			\State Derive $\bF, \bc, \bp, \bU$, and $t$ via solving (P2.2)
			\State Derive $\bq$ by sequentially solving \eqref{eq:location}
			\State Increase the penalty factor $\rho$
			\Until \ The penalty term converges below a predefined value
		\end{algorithmic}
	\end{algorithm}

	\subsection{Convergence and Complexity Analyses}
	We first analyze the convergence of the proposed algorithm.
	For a fixed penalty factor $\rho$, we define the objective function from (P2) as
	\begin{align}
		\cF (\bF, \bc, \bp, \bU, t, \bq)
		= t - \rho \sum_{k \in \cK} \sum_{m \in \cM}
		\lvert u_{k,m} - g_{k,m}^* f_{\mathrm{P},m} \rvert^2.
	\end{align}
	We first analyze the convergence of the SCA approach for the beamformer and slack variable optimization.
	Assuming the PA locations are fixed, let $\cV^{(\ell)}_{\mathrm{(P2.1)}}$ denote the solution at the $\ell$-th SCA iteration.
	By solving (P2.2), we can guarantee
	\begin{align}
		\cF\left(\cV^{(\ell)}_{\mathrm{(P2.1)}}, \bq\right) \leq
		\mathcal{F}\left(\cV^{(\ell+1)}_{\mathrm{(P2.1)}}, \bq\right),
	\end{align}
	since the solution $\cV^{(\ell+1)}_{\mathrm{(P2.1)}}$ is feasible and is an optimal solution of (P2.2).
	As the objective function monotonically increases through the SCA iterations, we can ensure convergence.
	Furthermore, the SCA approach guarantees a stationary point solution \cite{SCA}.
	
	Next, we analyze the convergence of the PA location optimization.
	With the other variables fixed, let $\bq^{(m-1)}$ and $\bq^{(m)}$ denote the PA locations before and after updating the $m$-th PA.
	Since the objective function in (P3) is separable with respect to the PA locations, we obtain
	\begin{align}
		\cF\left(\cV_{\mathrm{(P2.1)}}, \bq^{(m-1)}\right) \leq \cF \left(\cV_{\mathrm{(P2.1)}}, \label{eq:PA conv} \bq^{(m)}\right),
	\end{align}
	where this holds since the $m$-th PA location is updated to maximize the objective function while the other PA locations are fixed.
	Therefore, by sequentially updating all PA locations, we have
	\begin{align}
		\cF\left(\cV_{\mathrm{(P2.1)}}, \bq^{(0)}\right) \leq  \cdots \leq \cF \left(\cV_{\mathrm{(P2.1)}}, \bq^{(M)}\right),
	\end{align}
	guaranteeing convergence for the entire PA location optimization process.
	
	We now analyze the complexity of the proposed optimization algorithm.
	The main computational steps are solving (P2.2) via the SCA approach and updating the PA locations through one-dimensional searches.
	For (P2.2), the dimensions of the largest variables, i.e., the beamformer matrix $\bF$ and the slack variable $\bU$ are $N\times(K+1)$ and $K\times M$, respectively.
	Therefore, the total number of variables is in the order of $\mathcal{O}(K(M+N))$.
	As (P2.2) can be represented as a second-order cone programming (SOCP) problem, the complexity of the SCA approach is given as $\mathcal{O}\left(I_{\mathrm{SCA}}(K(M+N))^{3.5}\right)$ \cite{SOCPComp}, where $I_{\mathrm{SCA}}$ is the number of SCA iterations.
	For the PA location optimization, the $m$-th PA location is determined by a one-dimensional search over $Q_{\mathrm{P}}$ candidate locations.
	Since the objective function in (P3.1) requires $\mathcal{O}(K)$ computations for each candidate, sequentially updating all $M$ PA locations has the complexity of $\mathcal{O}(MKQ_{\mathrm{P}})$, where $Q_{\mathrm{P}}$ is the number of candidates for the one-dimensional search.
	Therefore, the overall complexity of the proposed optimization algorithm is given as
	\begin{align}
		\mathcal{O}\left( I_{\mathrm{AO}}\left(	I_{\mathrm{SCA}}(K(M+N))^{3.5}+MKQ_{\mathrm{P}}\right) \right),
	\end{align}
	where $I_{\mathrm{AO}}$ is the number of alternating optimization iterations.

	\section{Low Complexity Algorithm} \label{sec:low}
	In this section, we delineate our proposed low complexity algorithm.
	Based on the insights obtained from the simulation results in Section \ref{sec: simul}, we separate the roles of the PAs and CAs, so that the PAs transmit only the common stream and the CAs transmit only the private streams.
	For tractable PA location optimization, we first separate the large-scale fading and phase rotation of the PA as $\sqrt{\frac{\eta}{r_{k,m}^{\alpha_{\mathrm{P}}}}} $ and $e^{\frac{j 2 \pi}{\lambda} \left( n_g q_m + r_{k,m}\right) } $, respectively.
	This is possible because the phase rotation speed is significantly faster than the change within the large-scale fading factor. 
	As an example, consider a simple setting where $f_{\mathrm{c}} = 28$ GHz. 
	For the phase to rotate a total of $2 \pi$, the PA location should change approximately $0.8$ cm, which is negligible in terms of large-scale fading. 
	Therefore, by separating the large-scale fading and phase rotation, the low complexity algorithm is composed of the large-scale PA placement, local phase refinement, and power optimization steps.
	
	\subsection{Large-Scale PA Placement}
	As the common stream performance is limited by the minimum SINR of the users, we attempt to balance the large-scale fading by maximizing the harmonic mean of the PA-user large-scale fading power, defined as
	\begin{align}
		\mathrm{(P4):} \max_{\bq} \ &\left(\frac{1}{K}\sum_{k\in\cK}\frac{1}{G_k}\right)^{-1} \notag \\
		\mathrm{s.t.} \ &\text{\eqref{eq:1-f}-\eqref{eq:1-h}}, \notag
	\end{align}
	where $G_k = \sum_{m \in \cM} r_{k,m}^{-2}$, since $\alpha_P =2$.
	Note that $\eta$ is omitted as it does not affect the objective.
	The CA-user large-scale fading is not included as the common stream is now only transmitted by the PAs.
	
	To achieve this, we sequentially determine the PA locations.
	Assuming the placement of the $m$-th PA, let us define $b_k = \sum_{n=1}^{m-1} r_{k,n}^{-2}$, and $D_k(q) = (q - x_k)^2 + \mu_k$.
	With these variables, the harmonic mean maximization problem can be reduced into
	\begin{align}
		\argmax_{q_m} \left(\frac{1}{K}\sum_{k\in\cK}\frac{1}{G_k}\right)^{-1} &= \argmin_{q_m} \sum_{k \in \cK} \frac{1}{G_k} \notag \\
		&\stackrel{(a)}{=} \argmin_{q_m} \sum_{k \in \cK} \frac{D_k (q_m)}{D_k(q_m) b_k + 1},
	\end{align}
	where (a) holds because $G_k = b_k + 1 / D_k(q_m)$.
	Since $f(x)= x / (1 + b_k x)$ is a concave function, we can use the SCA approach, transforming the objective into
	\begin{align}
		\min_{q_m} \sum_{k \in \cK} F_k^{(\ell)} (q_m),
	\end{align}
	where the surrogate function is a first-order Taylor expansion of the objective function with respect to $D_k(q)$ as
	\begin{align}
		F_k^{(\ell)} (q_m) = w_k^{(\ell)} (D_k(q_m) - D_k(q_m^{(\ell)})) + \frac{D_k(q_m^{(\ell)})}{D_k(q_m^{(\ell)}) b_k + 1},
	\end{align}
	with $w_k^{(\ell)} = \frac{1}{(1 + b_k D_k(q_m^{(\ell)}))^2}$, where $q_m^{(\ell)}$ is the local point solution at the $\ell$-th iteration.
	Discarding all the constants unrelated to $q_m$, the problem is now reduced into
	\begin{align}
		\min_{q_m} \sum_{k \in \cK} w_k^{(\ell)} \left( \left(q_m - x_k\right)^2 + \mu_k \right).
	\end{align}
	Therefore, as the objective is convex with respect to $q_m$, we can derive the optimal location as 
	\begin{align}
		q_m^{(\ell+1)} = \frac{\sum_{k \in \cK} w_k^{(\ell)} x_k }{\sum_{k \in \cK} w_k^{(\ell)}}. \label{eq:PA placement}
	\end{align}
	By iteratively updating $q_m$ until convergence, the final location of the $m$-th PA $q_m^{\star}$ is projected onto the feasible PA location set $\cQ_m$.
	Through sequentially deriving all $M$ PA locations, we can easily derive the PA locations with simple closed-form operations.\footnote{Note that the obtained locations do not guarantee optimality.
	However, this enables a much simpler and intuitive approach, adequate for our low complexity algorithm.}
	
	\subsection{Local Phase Refinement}
	While the variable $G_k$ considers the large-scale fading factors, it does not consider the phase values that may coherently or destructively combine the signals.
	Recall the common stream signal term of the $k$-th user, given as
	\begin{align}
		S_k = \sum_{m \in \cM} a_{k,m},
	\end{align}
	where $a_{k,m} = \sqrt{\frac{\eta}{r_{k,m}^{\alpha_{\mathrm{P}}}}} e^{\frac{j 2 \pi}{\lambda} \left( n_g q_m + r_{k,m}\right) }$, where we neglect the power.
	To reinforce the weakest user, the objective can be expressed as
	\begin{align}
		\mathrm{(P5):} \max_{\bq} \ \min_{k \in \cK} \lvert S_k \rvert \notag \\
		\mathrm{s.t.} \ &\text{\eqref{eq:1-f}-\eqref{eq:1-h}}. \notag
	\end{align}
	By separating the variable related to the $m$-th PA, the $m$-th PA location can be derived as 
	\begin{align}
		q_m^{\star \star} = \argmax_{q_m \in \cQ_{m,2}} \min_{k \in \cK} |A_{k,m} + a_{k,m}|, \label{eq:phase refine}
	\end{align}
	where $A_{k,m}= \sum_{n \ne m} a_{k,n}$.
	Note, $\cQ_{m,2} = [q_m^{\star} - q_0, q_m^{\star} + q_0] \cap \cQ_m$, where $q_0$ is a small hyperparameter to only enforce a small range of movement for local phase refinement.
	By updating all $M$ PA locations, the final PA locations are obtained.
	
	\subsection{Power Optimization}
	Assuming that we adopt the ZF beamformer for the private streams in the CAs, the original optimization problem can then be reduced as
	\begin{align}
		\mathrm{(P6):} \max_{\bar{\bp}, \bc, t} \ &t \notag \\
		\mathrm{s.t.} \ &C_k + \bar{R}_{\mathrm{p,k}} \geq t, \tag{6-a} \label{eq:6-a} \\
		&\sum_{j \in \cK} C_j \leq \bar{R}_{\mathrm{c},k}, \tag{6-b} \label{eq:6-b} \\
		&C_k \geq 0, \tag{6-c} \label{eq:6-c}\\
		&\lVert\bar{\bp} \rVert^2 \leq P, \tag{6-d} \label{eq:6-d}
	\end{align}
	where $\bar{\bp} = \left[ \tilde{p}_1, \cdots, \tilde{p}_K, p_1, \cdots, p_M  \right]^{\mathrm{T}}$, with $\tilde{p}_k^2$ the power of the $k$-th private stream.
	The data rates for the $k$-th user can also be simplified as 
	\begin{align}	
		\bar{R}_{\mathrm{c},k} &= \log_2 \left(  1 + \frac{ \lvert  \bg^{\mathrm{H}}_k \bff_{\mathrm{P}} \rvert^2 }{\tilde{p}_k^2 \delta_k + \sigma^2}  \right), \\
		\bar{R}_{\mathrm{p},k} &= \log_2 \left(  1 + \frac{\tilde{p}_k^2 \delta_k }{ \sigma^2}  \right),
	\end{align}	
	where $\delta_k = \lvert \bh_k^{\mathrm{H}} \bar{\bff}_k\rvert^2$, and $\bar{\bff}_{k}$ is the normalized ZF beamformer for the $k$-th user.
	We observe that by using the ZF beamformer, the IUI has been reduced for both the common and private data rates.
	The reduced optimization problem (P6) is a subset of our original problem with a substantially smaller number of variables.
	Hence, we can utilize the same optimization approach that consists of $2K+M$ variables from the $K$ common rate-split, $K$ CA amplitude and $M$ PA amplitude variables.
	Assuming the same optimization approach, the overall low complexity algorithm is summarized in Algorithm 2.
	
		\begin{algorithm}[t]
		\begin{algorithmic} [1]
			\caption{Pseudocode for low complexity algorithm}
			\State Derive large-scale PA locations via \eqref{eq:PA placement}.
			\State Derive final PA locations via \eqref{eq:phase refine}.
			\State Derive normalized ZF beamformers.
			\State Optimize power variables by solving (P6).
		\end{algorithmic}
	\end{algorithm}
	
	\subsection{Complexity Analysis}
	Next, we analyze the complexity of the proposed low complexity algorithm.
	For the large-scale PA placement, each update requires $\cO (I_{\mathrm{SCA}}K)$ computations for all $M$ PA locations, hence the complexity is given as $\cO (MK I_{\mathrm{SCA}})$.
	For the local phase refinement, $Q_{\mathrm{R}}$ candidate locations are examined for each PA, resulting in the complexity of $\mathcal{O}(MKQ_{\mathrm{R}})$.
	After determining the PA locations, the CA beamformers are derived via a channel inverse operation, whose complexity is given as $\mathcal{O}(K^3)$.
	With the beamformer directions and PA locations fixed, the remaining optimization problem consists of $2K+M$ power and common rate allocation variables.
	By solving the reduced problem via the SCA approach, the complexity is given as $\mathcal{O}\left(I_{\mathrm{SCA}}(K+M)^{3.5}\right)$.
	Therefore, the overall complexity of the low complexity algorithm is derived as
	\begin{align}
		\mathcal{O}\left(K^3+MKQ_{\mathrm{R}}	+I_{\mathrm{SCA}}(MK + (K+M)^{3.5})\right).
	\end{align}
	Considering $Q_{\mathrm{P}} \gg Q_{\mathrm{R}}$, the proposed low complexity algorithm shows substantially lower complexity compared to the optimization algorithm.

	\begin{figure}[t] 
		\centering
		\includegraphics[width=1 \columnwidth]{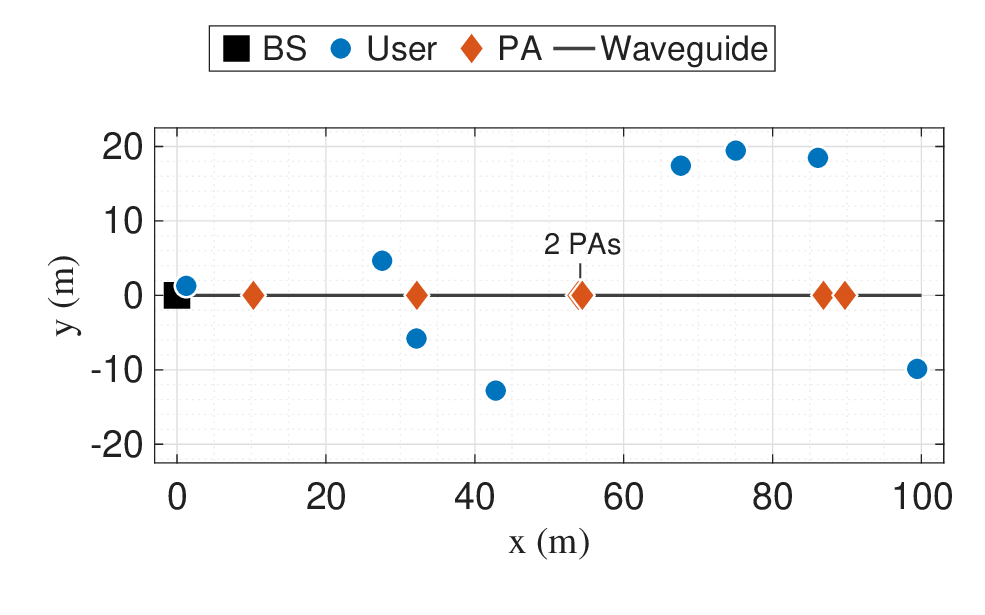}
		\caption{Simulation environment.} 
		\label{fig:AboutLayout}
	\end{figure}

	\section{Simulation Results} \label{sec: simul}
	In this section, we verify the performance of our proposed algorithms via simulation results.
	Unless stated otherwise, the simulation environment is defined as Fig. \ref{fig:AboutLayout}, where the center of the CAs is located at $\bar{\br}_{\mathrm{C}} = [0 , 0, 10]$ m, and the users are uniformly distributed within a rectangle with the diagonal vertices $[0,20,1]$ m and $[100, -20 , 1]$ m.
	The dielectric waveguide is deployed along the center of the area from $[0,0, 10]$ m to $[100, 0 , 10]$ m.
	Unless stated otherwise, the number of CAs, PAs, users, and transmit power are $N = 16, M= 6, K = 8,$ and $P = 30$ dBm.
	The channel parameters are given as $f_{\mathrm{c}} = 28$ GHz, $\sigma^2 = -94$ dBm, $\eta = (\lambda / 4 \pi)^2, \kappa = 10$ dB, $\alpha_{\mathrm{C}} = 2.8, \alpha_{\mathrm{P}} = 2$, and the PA-related parameters are given as $\Delta = 0.1$ m and $n_g = 1.4$ \cite{PASSRate}.
	The hyperparameters for the proposed algorithms are defined as $\rho = 5\times 10^{-4}$, where $\rho$ is multiplied by $10$ for each iteration, and $q_0 = \lambda / n_g$.
	
	We denote our proposed optimization algorithm as \textbf{OPT} and low complexity algorithm as \textbf{LOW}.
	For the initialization of OPT, we adopt the PA locations from LOW, and the ZF beamformer and left singular vector beamformer are used for the private streams and common stream of the CAs.
	The power ratio between the PAs and CAs is initialized as $1:1$, the power ratio between the common and private streams of the CAs is initialized as $1:4$, and the power is equally distributed between the private streams.
	To corroborate the performance of our algorithms, we adopt two benchmarks as follows.
	\begin{itemize}
		\item \textbf{NoPA}: NoPA is a benchmark where only the CAs are used for communication.
		The BS adopts $K$ private streams and a single common stream, and is implemented by setting the power towards the PAs as zero.		
		
		\item \textbf{NoCA}: NoCA is a benchmark where only the PAs are used for communication. 
		The framework utilizes a single common stream, and is implemented by setting the CA beamformer power to zero.

	\end{itemize}

	\begin{figure}[t] 
		\centering
		\includegraphics[width=0.9 \columnwidth]{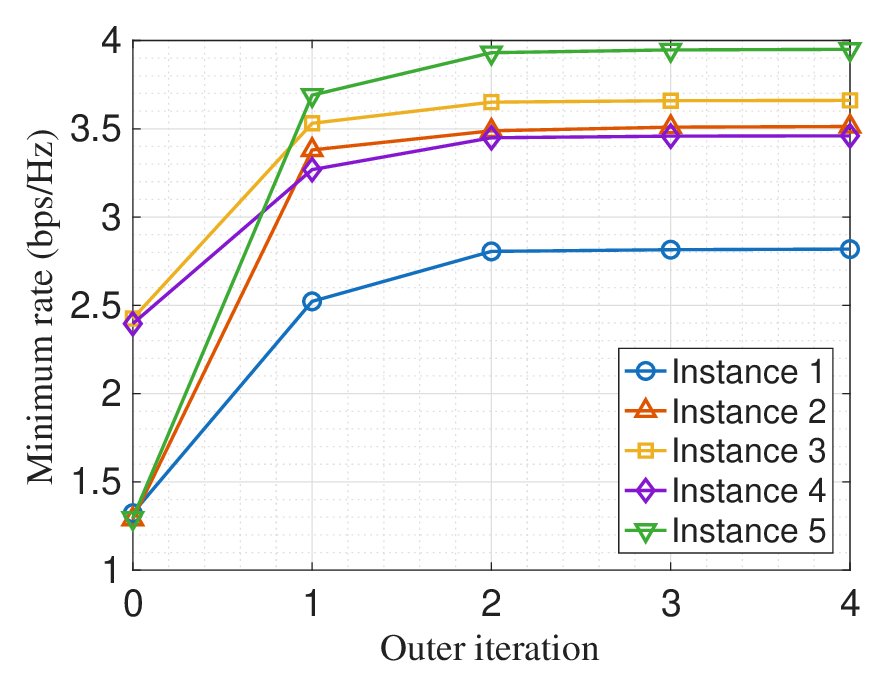}
		\caption{Minimum rate with respect to the number of outer iterations.} 
		\label{fig:AboutConv5}
	\end{figure}
	
	\begin{figure}[t] 
		\centering
		\includegraphics[width=0.9 \columnwidth]{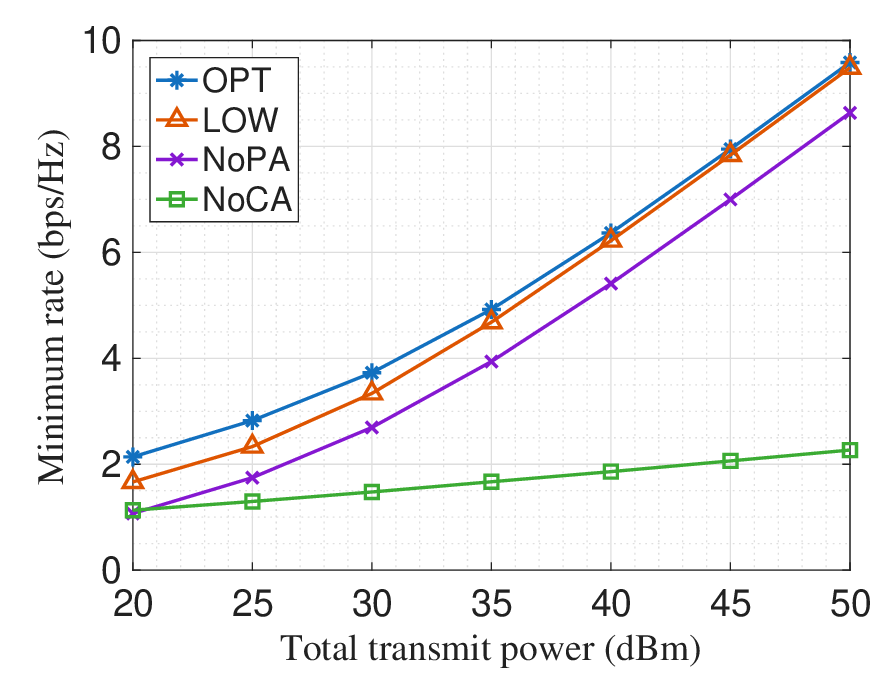}
		\caption{Minimum rate with respect to the transmit power.} 
		\label{fig:AboutP}
	\end{figure}
	
	In Fig. \ref{fig:AboutConv5}, we plot the minimum rate of OPT for five random instances with respect to the number of outer iterations.
	As expected, the minimum rate increases until convergence.
	Also, most of the performance increase occurs in only a few iterations, demonstrating the fast convergence of our proposed optimization algorithm.

	In Fig. \ref{fig:AboutP}, we plot the minimum rate with respect to the transmit power.
	We first observe that our proposed algorithms achieve the highest performance.
	Comparing the gap between OPT and NoCA, this verifies our key motivation that integrating the PAs and CAs provides great benefits, as the performance significantly increases.
	Furthermore, the gap between OPT and NoPA also implies that using even a single PA waveguide creates large benefits.
	The performance of LOW is higher than NoPA and NoCA, which rely on heavy optimization approaches.
	The small gap between OPT and LOW demonstrates that our proposed low complexity algorithm achieves satisfactory performance even with small computational complexity.
	
	\begin{figure}[t] 
		\centering
		\includegraphics[width=0.9 \columnwidth]{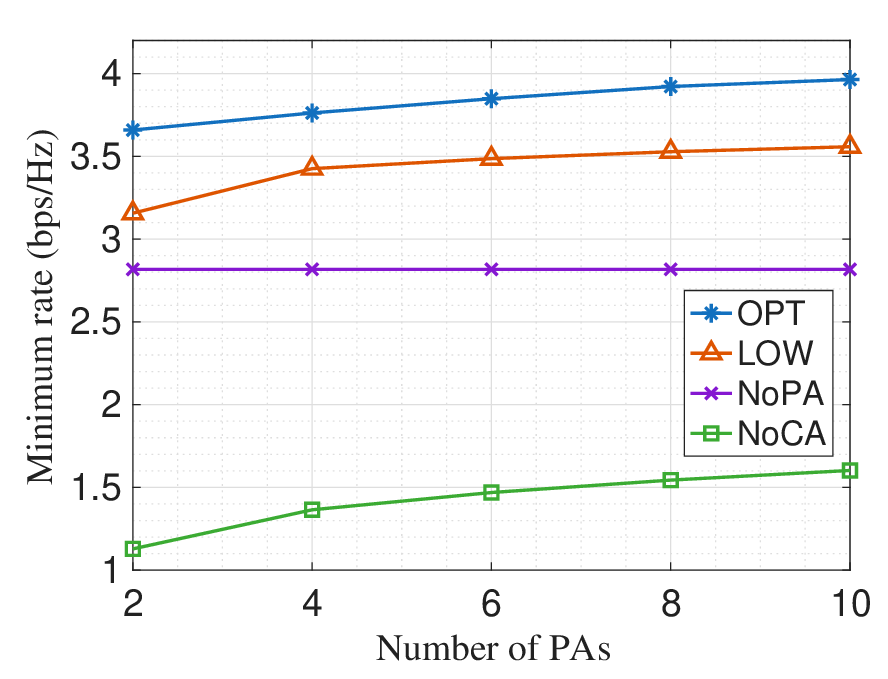}
		\caption{Minimum rate with respect to the number of PAs.} 
		\label{fig:AboutM}
	\end{figure}
	
	In Fig. \ref{fig:AboutM}, we plot the minimum rate with respect to the number of PAs.
	As the flexibility of distributing the signals increases with the increase of PAs, the performance of all algorithms except NoPA increases.
	The performance increases rapidly at first, but slowly converges because after a sufficient number of PAs exist, the benefit from including another PA is marginal.
	Both OPT and LOW have much higher performance than the benchmarks, again displaying the superiority of our proposed algorithms.
	
	\begin{figure}[t] 
		\centering
		\includegraphics[width=0.9 \columnwidth]{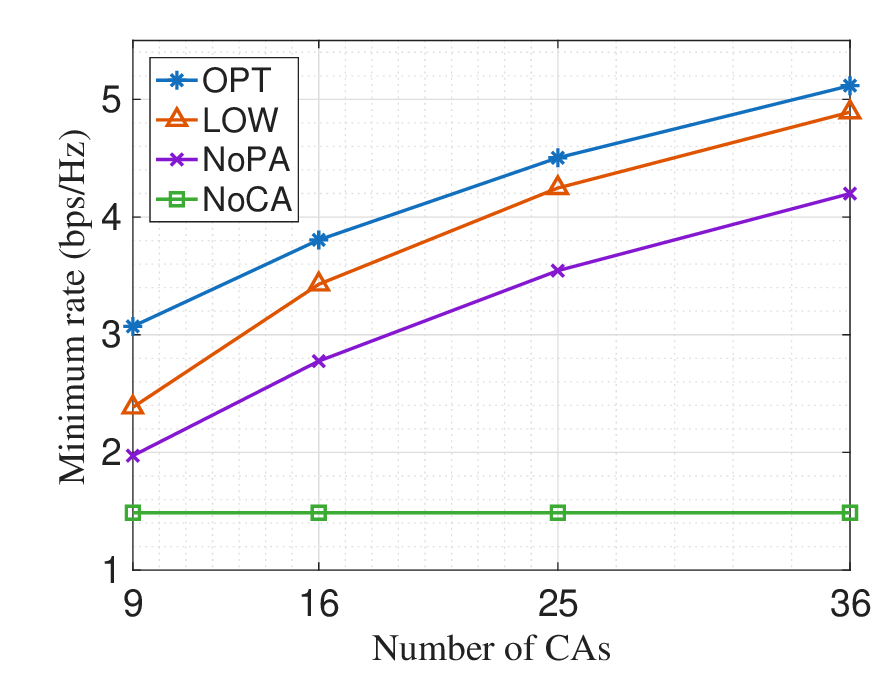}
		\caption{Minimum rate with respect to the number of CAs.} 
		\label{fig:AboutN}
	\end{figure}
	
	In Fig. \ref{fig:AboutN}, we plot the minimum rate with respect to the number of CAs.
	Naturally, the performance increases as the number of antennas increases. 
	Our proposed algorithms maintain the highest performance with a large number of CAs.

	\begin{figure}[t] 
		\centering
		\includegraphics[width=0.9 \columnwidth]{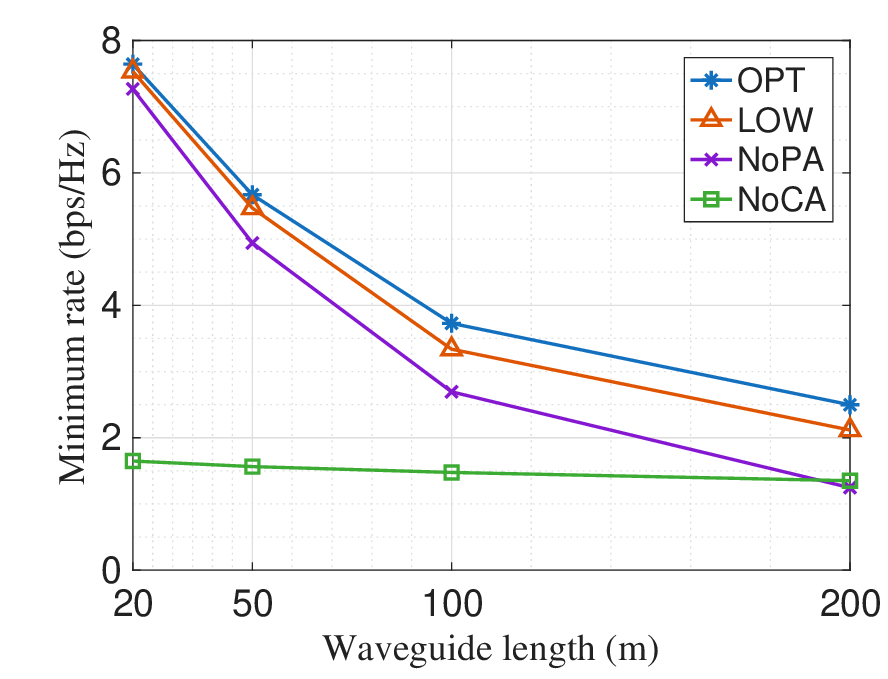}
		\caption{Minimum rate with respect to the dielectric waveguide length.} 
		\label{fig:AboutLength}
	\end{figure}

	In Fig. \ref{fig:AboutLength}, we plot the minimum rate with respect to the dielectric waveguide length.
	The user distribution expands correspondingly to the waveguide length.
	As the length increases, the performance of OPT, LOW, and NoPA decreases as the free space channel suffers from increased pathloss.
	In contrast, the performance of NoCA is approximately constant with no waveguide attenuation, corroborating the benefits of using PAs.
	The performance of OPT and LOW decrease slowly and always maintain the highest performance, implying that they both utilize the two antenna structures efficiently.
	We also observe an intersection between NoPA and NoCA, emphasizing that without the joint use of PAs and CAs, there is no rule-of-thumb antenna structure to utilize.

	\begin{figure}[t] 
		\centering
		\includegraphics[width=0.9 \columnwidth]{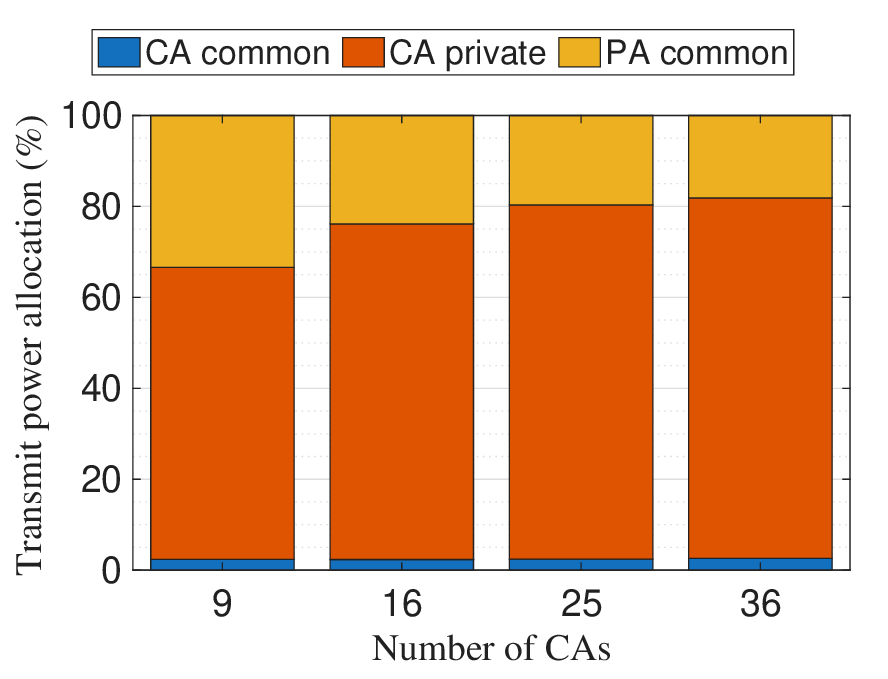}
		\caption{Power ratio of data streams with respect to the number of CAs.} 
		\label{fig:AboutCP}
	\end{figure}

	In Fig. \ref{fig:AboutCP}, we plot the power ratio of the data streams with respect to the number of CAs.
	As expected, the common stream power is clearly dominant in the PAs, verifying that with the capability of distributing the signal with smaller large-scale fading, the PAs are advantageous in transmitting the common stream.
	It also opens a new possibility where the CAs transmit only the private streams and the PA transmits only the common stream, motivating LOW.
	This implies that the CAs use SDMA, which is already implemented, and the PAs will only require transmitting the common stream, greatly reducing implementation complexity.
	The results show that the private stream power ratio increases as the number of antennas increases.
	This is expected, as with the increase of CAs, the spatial resolution of the CAs will increase, allowing higher efficiency on the private streams.
	
	\begin{figure}[t] 
		\centering
		\includegraphics[width=0.9 \columnwidth]{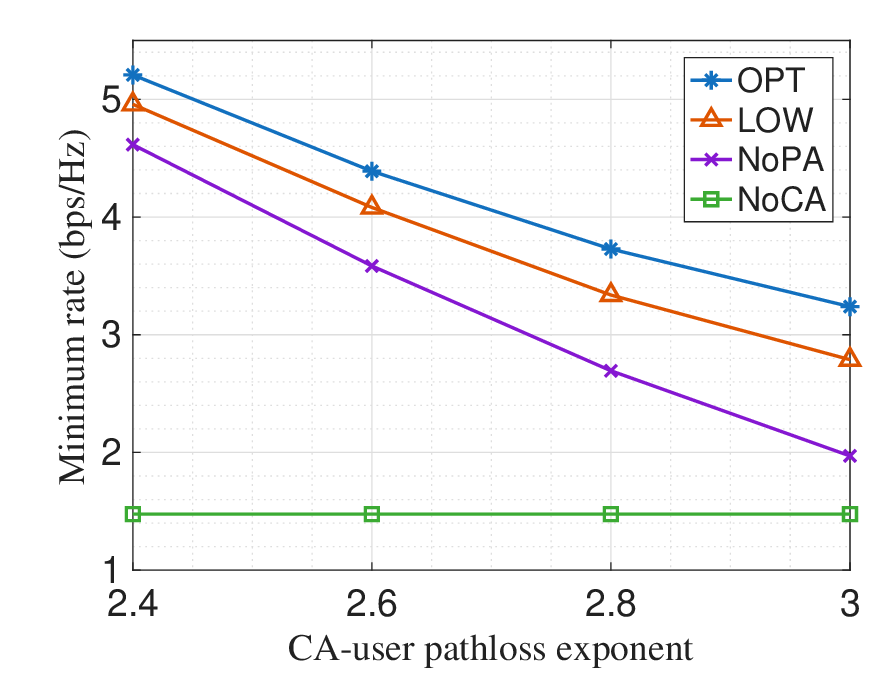}
		\caption{Minimum rate with respect to the CA-user pathloss exponent.} 
		\label{fig:AboutPL}
	\end{figure}
	
	In Fig. \ref{fig:AboutPL}, we plot the minimum rate with respect to the CA-user pathloss exponent.
	As NoCA does not consider CAs, the performance is unaffected.
	The results imply that even when the CA-user channel is strong, the gap between NoPA and OPT shows that jointly utilizing PAs and CAs increases the performance.
	Furthermore, the results show that our proposed algorithms adapt well to various scenarios with disparate PA and CA channel gains.
	
	\begin{figure}[t] 
		\centering
		\includegraphics[width=0.9 \columnwidth]{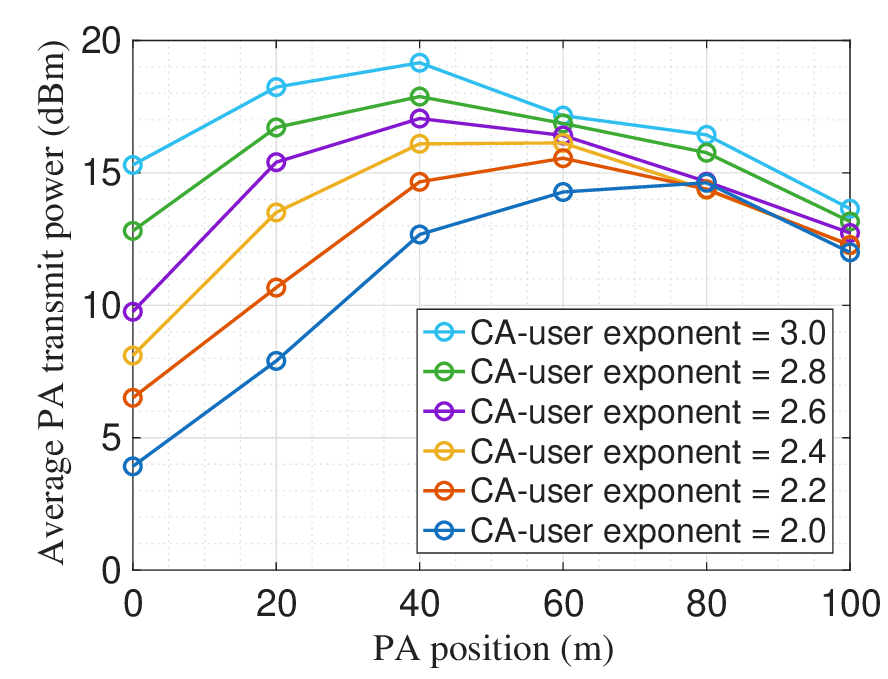}
		\caption{Average power with respect to the fixed PA positions.} 
		\label{fig:AboutPA}
	\end{figure}
	
	In Fig. \ref{fig:AboutPA}, we plot the average power with respect to the PA positions for different CA-user pathloss exponents.
	To observe the effect of only the power allocation, we fix the PA positions by uniformly placing the PAs.
	First of all, we observe that the power is concentrated towards the PAs as the exponent increases.
	This is natural as more power will be lost if the exponent is larger, encouraging the power towards the more efficient PAs.
	The results show that most of the power is distributed to the middle point, slightly tilting towards the BS.
	This is because the middle point can benefit the users in all areas, and it tilts towards the users close to the BS to overcome the interference-limited environments.

	\section{Conclusion} \label{sec:concl}
	
	In this paper, we proposed PICS, a system that integrates both PAs and CAs to enjoy their full potential.
	Furthermore, we adopted RSMA to consider the characteristics of PICS, transmitting only the common stream via the PA while transmitting both common and private streams at the CAs. 
	To corroborate the potential of PICS, the formulated minimum rate maximization problem was meticulously transformed and solved via the SCA approach and one-dimensional searches.
	Furthermore, to compensate for the high complexity of the proposed optimization algorithm, a multi-step low complexity algorithm was proposed that utilizes the features of PAs.
	The simulation results successfully verified that PICS indeed achieves much higher performance compared to benchmarks that only utilize PAs or CAs.
	Through this early work, PICS has the potential to be generalized to a variety of scenarios by jointly utilizing the existing CA with the newly deployed PAs.


	\bibliographystyle{IEEEtran}
	\bibliography{PINCH_bib}
	
\end{document}